\pdfoutput=1
\documentclass[aps,prb,reprint,floatfix,letterpaper,amsmath,amssymb]{revtex4-2}
\usepackage[utf8]{inputenc}

\usepackage{graphicx,bm,tabularx,booktabs,array}
\usepackage[hidelinks]{hyperref}
\usepackage{placeins}

\usepackage{needspace,etoolbox}
\begin{document}
\title{Universal charge-density model for predicting the electronic structure of high-pressure materials}
\author{Yizhou Chen}
\author{Xiwen Li}
\author{Xingao Gong}
\author{Hongjun Xiang}
\email[Contact author: ]{hxiang@fudan.edu.cn}
\affiliation{Key Laboratory of Computational Physical Sciences (Ministry of Education), Institute of Computational Physical Sciences, State Key Laboratory of Surface Physics, and Department of Physics, Fudan University, Shanghai 200433, China}
\date{December 17, 2026}
\begin{abstract}
Predicting the electronic structure of materials under high pressure is essential for understanding pressure-induced phases and superconductivity. However, self-consistent density functional theory is costly when applied to large sets of candidate structures. Existing universal machine-learning electronic-structure models are trained mainly on ambient-pressure structures. We benchmark three representative models---Uni-HamGNN, DeepH-UMM, and EdenGNN---on compressed \(\mathrm{H_3S}\) (\(\sim 200\text{ GPa}\)) and find substantial band errors. Without retraining, the error of the released EdenGNN model increases rapidly with pressure and exceeds that of an atomic reference at 300 GPa and above. Here we train a universal charge-density model for high-pressure materials based on EdenGNN, using high-pressure structures primarily from the High-pressure Crystal Structure Database (HPCSD) and multielement compositions from the Materials Project. Using a single set of parameters, the model predicts the valence-density correction to an atomic reference for subsequent fixed-density band calculations. Evaluated on 9,343 held-out structures at pressures up to 1000 GPa, the model reduces the mean charge-density error from 7.59\% to 1.05\% and the mean band error from 645.5 to 69.7 meV relative to the atomic reference. These results demonstrate that a single charge-density model can support accurate fixed-density electronic-structure calculations across diverse high-pressure chemical systems.
\end{abstract}
\maketitle
\section{Introduction}

Electronic structure is central to understanding pressure-induced phases and emergent properties in compressed materials. Both the transparent insulating state of dense sodium \cite{ma2009sodium} and the high-temperature superconductivity of sulfur hydrides \cite{drozdov2015sulfur} and lanthanum hydrides \cite{drozdov2019lah} originate from distinct electronic states formed under pressure. Band dispersion and the distribution of states near the Fermi energy determine whether a material is metallic or insulating and underlie studies of transport and superconductivity. Consequently, screening the large numbers of candidate structures produced by high-pressure structure searches requires efficient and reliable electronic-structure calculations.

Kohn--Sham density functional theory (DFT) obtains the ground-state density and Hamiltonian by self-consistent solution \cite{hk1964,ks1965}, but repeating it across many structures and pressure points is computationally expensive. Machine learning offers two approaches to universal electronic-structure modeling. One predicts the equivariant Hamiltonian matrix, as in Uni-HamGNN \cite{universalham2024,uniham2026}, DeepH-UMM \cite{universal_deeph2024}, and NextHAM \cite{nextham2025}; the other predicts the charge density, as in EdenGNN \cite{eden2025} and ChargE3Net \cite{charge3net2024}. Because these universal models are trained mainly on ambient-pressure structures, whether they remain reliable under high pressure is an open question.

In this work, we first benchmark three released ambient-pressure universal models---Uni-HamGNN \cite{universalham2024,uniham2026}, DeepH-UMM \cite{universal_deeph2024}, and EdenGNN \cite{eden2025}---on the prototypical high-pressure superconductor \(\mathrm{H_3S}\) (\(\sim 200\text{ GPa}\)). All three models show substantial band errors on this compressed benchmark. For EdenGNN, pressure-stratified testing further shows that the ambient-pressure model loses its advantage over an atomic reference in the 200--300 GPa interval and is less accurate than that reference at 300 GPa and above. To overcome this limitation, we train a universal charge-density model on high-pressure structures primarily from the High-pressure Crystal Structure Database (HPCSD) \cite{hpcsd2026}, supplemented with multielement compositions from the Materials Project \cite{mp2013}. Following EdenGNN \cite{eden2025}, a single set of model parameters predicts the valence-density correction to a directly constructible atomic reference across chemical systems without per-system retraining \cite{eden2025,ramakrishnan2015}, and the reconstructed density is then used to construct the Hamiltonian and compute bands \cite{eden2025,charge3net2024}. We evaluate density accuracy and fixed-density band accuracy separately on held-out test structures spanning 72 elements and pressures up to 1000 GPa. Incorporating high-pressure training data lowers the mean density error from 7.59\% to 1.05\% (median from 7.22\% to 0.72\%) and the mean band error from 645.5 to 69.7 meV (median from 511.1 to 38.9 meV) relative to the atomic reference, keeping the median band error below one-eighth of the atomic-reference value in every pressure interval. To our knowledge, this is the first universal machine-learning electronic-structure model explicitly validated for high-pressure band-structure calculations across chemical systems using a single set of parameters.

\section{Methods and data}

\subsection{Model and electronic-structure calculations}

We adopt the equivariant graph architecture and difference-density representation of EdenGNN \cite{eden2025} to predict charge densities across high-pressure chemical systems with a single set of parameters. Given a periodic structure \(X = (\mathbf{A}, \{Z_i, \mathbf{R}_i\})\) and its real-space grid geometry, the network predicts the valence-electron difference density \(\Delta\rho_\theta\) relative to a numerical atomic reference \(\rho_{\rm at}\), reconstructing the total valence density as \(\widehat\rho(\mathbf{r}; X) = \rho_{\rm at}(\mathbf{r}; X) + \Delta\rho_\theta(\mathbf{r}; X)\); external pressure enters implicitly through the compressed lattice rather than as a separate input. The network is trained by minimizing the per-structure full-grid mean absolute error \cite{eden2025,ramakrishnan2015}. Reference-density acceptance criteria, network details, and training configurations are given in Secs. S2--S3 of the Supplemental Material \cite{smnote}.

For each structure, we construct the effective potential and Hamiltonian from the reconstructed density, then calculate non-self-consistent Kohn--Sham bands along specified high-symmetry paths \cite{ks1965}. All reference calculations for the dataset and all fixed-density band evaluations of the present model use OpenMX 3.9 with the Perdew--Burke--Ernzerhof (PBE) functional, non-spin-polarized scalar-relativistic settings (spin--orbit coupling disabled), and a 500 Ry integration-grid cutoff \cite{openmx2003,openmx2004,pbe1996,openmx2019data} (separate VASP benchmarks for EdenGNN are detailed in Supplemental Material Secs. S6--S7). Bands from the predicted density, the atomic reference, and the self-consistent reference density are computed in the original calculation cell using the same grid and wave-vector paths to ensure direct comparability; SCF convergence procedures and reference-spectrum checks are detailed in Supplemental Material Secs. S2--S3.

\subsection{Dataset and partition}

\begin{figure*}[t]
\centering
\includegraphics[width=0.98\textwidth,trim=0 7bp 0 0,clip]{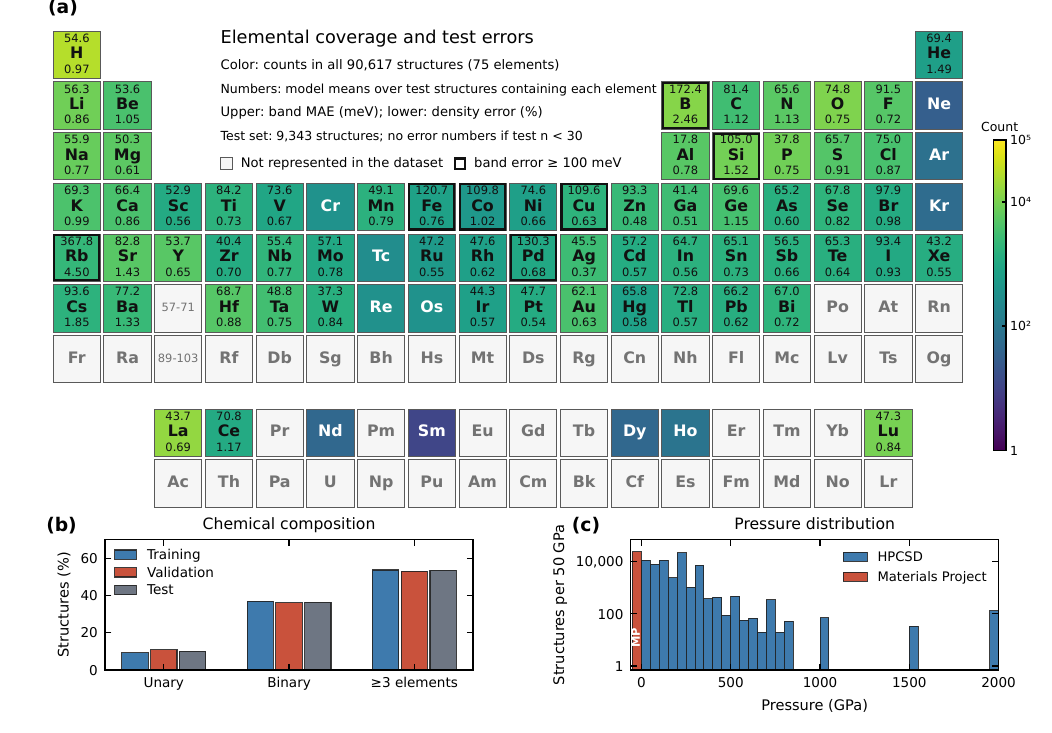}
\par\nointerlineskip
\setlength{\abovecaptionskip}{3pt}
\caption{Structural coverage and element-resolved test errors. (a) Color: number of the 90,617 dataset structures containing each element (logarithmic scale); gray: elements absent from the dataset. Upper and lower annotations give the model's mean band error (meV) and mean density error (\%), respectively, for test structures containing that element (Eqs. (2) and (1)); not shown for elements with fewer than 30 test structures. Bold frames: band error of at least 100 meV. (b) Fractions of unary, binary, and three-or-more-element structures in the training, validation, and test splits. (c) Number of structures per 50 GPa pressure interval for HPCSD (blue) and Materials Project (red). All Materials Project structures are at ambient pressure; their single bar is drawn left of 0 GPa.}
\label{fig:structural-coverage}
\end{figure*}

Structures are drawn from the High-pressure Crystal Structure Database (HPCSD) \cite{hpcsd2026} (combining literature-derived structures and CALYPSO structure searches \cite{calypso2010}, 65,977 structures) and the Materials Project \cite{mp2013} (24,640 structures). Figure \ref{fig:structural-coverage} summarizes the elemental, chemical, and pressure coverage of all 90,617 structures, spanning 75 elements and 13,145 distinct chemical systems (defined as element sets). The fixed split contains 72,271 training, 9,003 validation, and 9,343 test structures, with test pressures extending up to 1000 GPa within the training-pressure range. Overall evaluations of the present model use all 9,343 test structures, whereas the pressure-stratified density comparison with the released EdenGNN model uses a 1,544-structure stratified subset.

To reduce leakage of related configurations across splits, we first grouped structures using HPCSD structural and phase metadata and Materials Project identifiers. We then connected matched structures using geometric hashing and strict structure matching, forming related-structure groups, and assigned each group to a single split. The training, validation, and test partitions contain 21,646, 2,639, and 2,615 groups, respectively, with no overlap in sample identifiers or groups. Training and validation data used at all training stages were likewise disjoint from the test set. All 9,343 test structures are included in both the density and fixed-density band evaluations, including structures for which the model error exceeds that of the atomic reference. Grouping rules, matching tolerances, and isolation checks are detailed in Supplemental Material Sec. S3.

\subsection{Evaluation metrics}

We evaluate the accuracy of the reconstructed density and the resulting non-self-consistent bands separately. For structure \(i\), the density error \(e_{\rho,i}\) is defined as the integrated absolute error normalized by the valence-electron count,

\[\begin{aligned}e_{\rho,i}(\widetilde\rho_i)&=100\%\,\frac{v_i\sum_{g=1}^{M_i}|\Delta\widetilde\rho_{ig}-\Delta\rho^{\rm ref}_{ig}|}{N^{\rm val}_{e,i}},\\ v_i&=\frac{|\det\mathbf A_i|}{M_i},\qquad N^{\rm val}_{e,i}=\sum_{a\in i} Z_a^{\rm val},\end{aligned}\tag{1}\]

where \(\Delta\widetilde\rho_i = \widetilde\rho_i - \rho_{{\rm at},i}\), \(M_i\) and \(v_i\) are the number of grid points and volume per grid point, and \(Z_a^{\rm val}\) is the valence-electron count in the chosen pseudopotential. The atomic reference corresponds to \(\widetilde\rho_i = \rho_{{\rm at},i}\).

The band error \(e_{{\rm band},i}\) is the mean absolute eigenvalue difference within \(\pm 10\text{ eV}\) of the reference Fermi energy \(E_{F,i}^{\rm ref}\),

\[\begin{aligned}e_{{\rm band},i}&=\frac{1}{|\mathcal W_i|}\sum_{(n,\mathbf k)\in\mathcal W_i}\left|\widehat\varepsilon_{in\mathbf k}-\varepsilon^{\rm ref}_{in\mathbf k}\right|,\\ \mathcal W_i&=\{(n,\mathbf k):|\varepsilon^{\rm ref}_{in\mathbf k}-E^{\rm ref}_{F,i}|\le 10\ {\rm eV}\}.\end{aligned}\tag{2}\]

At each wave vector, eigenvalues are paired by energy-sorted band index, with no energy shift; the reference Fermi energy is used as the energy zero. The energy window is defined by the reference spectrum and is nonempty for all 9,343 test structures. Both metrics are calculated for each structure and summarized with equal weight using the mean, median, and 95th percentile (P95). Sampling variability is quantified by percentile 95\% confidence intervals obtained from 1,000 bootstrap resamples of the 2,615 related-structure groups (Supplemental Material Sec. S3).

\section{Results}

\subsection{Comparison with existing universal electronic-structure models}

\label{sec:edengnn}

To assess how universal electronic-structure models trained primarily on ambient-pressure structures perform under strong compression, we benchmark three released models alongside the present model on the high-pressure superconductor \(\mathrm{H_3S}\) (\(Im\bar{3}m\), \(a = 3.09\text{ \AA}\), \(\sim 200\text{ GPa}\)) \cite{drozdov2015sulfur}. The released models are two Hamiltonian models, Uni-HamGNN \cite{universalham2024,uniham2026} and DeepH-UMM \cite{universal_deeph2024}, and one charge-density model, EdenGNN \cite{eden2025}. Each prediction is compared with a DFT reference calculated using matching software and basis settings {[}Figs. \ref{fig:universal}(a)--\ref{fig:universal}(d){]}; details are provided in Supplemental Material Sec. S7. Over the \(\pm 10\text{ eV}\) window around \(E_F^{\mathrm{ref}}\), both ambient-pressure Hamiltonian models show severe band distortion, with band MAEs of 1,680 meV for Uni-HamGNN and 1,987 meV for DeepH-UMM (after Hungarian band matching). EdenGNN preserves the overall band structure but shows sizable shifts across the valence and conduction bands (716.3 meV). In contrast, the present model reproduces the DFT band dispersion throughout the window with an MAE of 88.1 meV.

\begin{figure*}[t]
\centering
\includegraphics[width=0.98\textwidth]{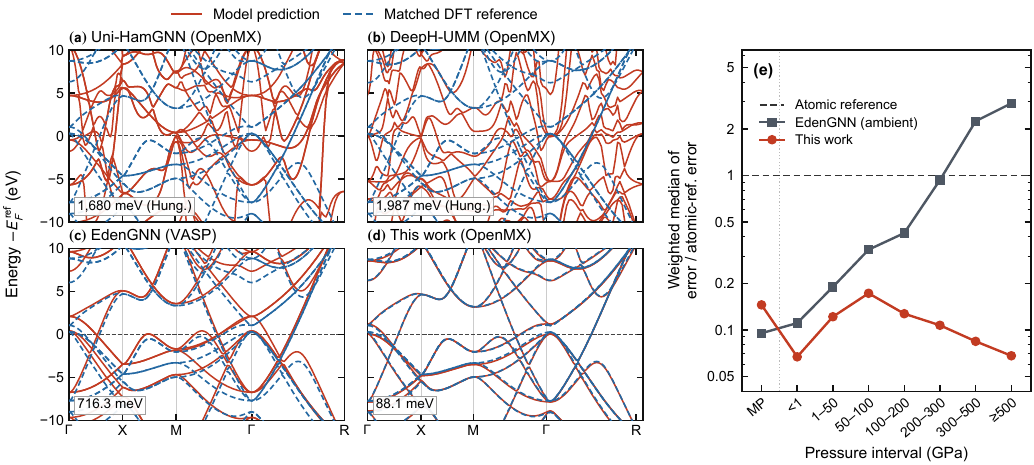}
\par\nointerlineskip
\setlength{\abovecaptionskip}{3pt}
\caption{Comparison with existing universal electronic-structure models under high pressure. (a)--(d) Band structures of high-pressure $\mathrm{H_3S}$ ($Im\bar{3}m$, $a = 3.09\text{ \AA}$, $\sim 200\text{ GPa}$) \cite{drozdov2015sulfur} predicted by (a) Uni-HamGNN \cite{universalham2024,uniham2026}, (b) DeepH-UMM \cite{universal_deeph2024}, (c) EdenGNN \cite{eden2025}, and (d) this work (solid red lines), compared against DFT references under matching software and basis settings (dashed blue lines) over $E - E_F^{\mathrm{ref}} \in [-10, 10]\text{ eV}$. Annotations give band MAEs within the $\pm 10\text{ eV}$ window (Hungarian-matched for the two Hamiltonian models). (e) Stratified charge-density error of EdenGNN (ambient-pressure model) and this work, each divided by the error of its own atomic reference (VASP for EdenGNN, OpenMX for this work), shown as inverse-inclusion-probability weighted medians of the per-structure ratio across 1,544 test structures by pressure interval; values below 1 indicate an improvement on the atomic reference. MP: Materials Project structures (ambient pressure); other intervals: HPCSD only.}
\label{fig:universal}
\end{figure*}

To quantify how this degradation varies with pressure and chemistry, we applied the released EdenGNN model \cite{eden2025} to a stratified sample of 1,544 test structures. The sample comprises 200 Materials Project structures, 200 HPCSD structures in each of the first six pressure intervals (199 in two intervals), and all 146 structures in the highest-pressure interval. Reference and atomic-reference densities were recomputed with VASP using the HPCSD settings \cite{hpcsd2026} (Supplemental Material Sec. S6). Density errors are defined as in Eq. (1), and all statistics are weighted by the inverse inclusion probability. Because the EdenGNN and present-model calculations use different codes, each model is compared with its own atomic reference {[}Fig. \ref{fig:universal}(e){]}.

Below 200 GPa, EdenGNN still improves on its atomic reference, but this advantage diminishes monotonically with pressure. The median errors of EdenGNN and the atomic reference are comparable at 200--300 GPa. At 300 GPa and above, the EdenGNN median error is 2--3 times the atomic-reference median, and more than 75\% of structures have larger errors with EdenGNN than with the atomic reference. On the same structures, the weighted median of the per-structure error ratio of the present model remains below 0.18 in every interval, with at most 6\% of structures no better than its atomic reference. These results show that the ambient-pressure universal models tested above lose accuracy substantially under strong compression.

\subsection{Overall charge-density accuracy}

Density errors defined by Eq. (1) were obtained for all 9,343 test structures. The mean model error is 1.054\% (95\% CI 0.897\%--1.248\%), compared with 7.594\% for the atomic reference. The median errors are 0.717\% and 7.217\%, respectively; their distributions are shown in Fig. 3(a).

The learned correction lowers the density error relative to the atomic reference in 9,292 structures (99.45\%); the paired comparison for all structures is shown in Fig. 3(b).

\subsection{Source-resolved accuracy and pressure coverage}

We evaluate the Materials Project and HPCSD subsets separately; they contain different compositions and pressure coverage. The Materials Project test subset contains 2,359 ambient-pressure structures; the HPCSD subset contains 6,984 structures spanning 0--1000 GPa. Structures containing four or more elements account for 26.3\% of the Materials Project subset and 2.1\% of the HPCSD subset. The two sources therefore differ in composition and pressure range: HPCSD supplies high-pressure coverage, and Materials Project a broader range of multielement compositions.

The model's mean, median, and 95th-percentile density errors are 0.738\%, 0.595\%, and 1.560\% for Materials Project, and 1.161\%, 0.767\%, and 3.708\% for HPCSD. The compound subset with at least two elements at 100 GPa or above has model median and P95 errors of 0.708\% and 2.389\%.

Figures 3(c) and 3(d) stratify HPCSD only, because all Materials Project structures are near ambient pressure. The pressure intervals are nonoverlapping, with structures at the same pressure assigned to the same interval. Each interval reports the median and P95 for both the model and the atomic reference. Across the seven intervals, the model's median density error ranges from 0.65\% to 1.18\%, and its median band error ranges from 22.2 to 53.5 meV. In every interval, the median band error remains below one-eighth of the atomic-reference value. Pressure dependence is most apparent in a heavier upper tail in the 50--200 GPa range {[}Figs. 3(c) and 3(d){]}. Overall, the model maintains robust accuracy up to 1000 GPa without systematic degradation as pressure increases.

\begin{figure}[!htbp]
\centering
\includegraphics[width=0.98\columnwidth]{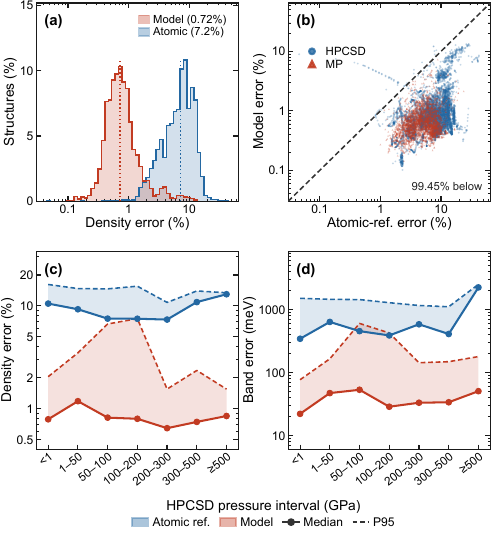}
\par\nointerlineskip
\setlength{\abovecaptionskip}{3pt}
\caption{Density and band errors. (a) Distribution of the per-structure density error over all 9,343 test structures (blue: atomic reference, red: model; dotted lines: medians). (b) Paired per-structure density errors across all 9,343 test structures: HPCSD (6,984; blue circles) and Materials Project (2,359; red triangles); the dashed line marks equal error, with 99.45\% of structures below. (c) Density error and (d) band error within $E_F^{\rm ref}\pm10$ eV, by pressure interval, for the 6,984 HPCSD test structures (per-interval counts in Supplemental Material Table S10); blue: atomic reference, red: model; solid lines with circles: median; dashed lines: 95th percentile (P95); shading: range between them. Intervals are left-closed; the last extends to 1000 GPa.}
\label{fig:density-combined}
\end{figure}

\subsection{Element-resolved prediction errors}

\label{sec:element-errors}

To examine chemical variation within the test population, Fig. \ref{fig:structural-coverage}(a) reports the mean model error for structures containing each element. The test set contains 72 of the 75 dataset elements; 64 have at least 30 test structures and are numerically annotated. Each multielement structure contributes its full-structure error once to the subset for each constituent element. Thus, the plotted values describe structures containing a given element rather than errors assigned to individual atoms. The variation across element subsets is not captured by the full-test average.

\begin{figure}[!htbp]
\centering
\includegraphics[width=0.98\columnwidth]{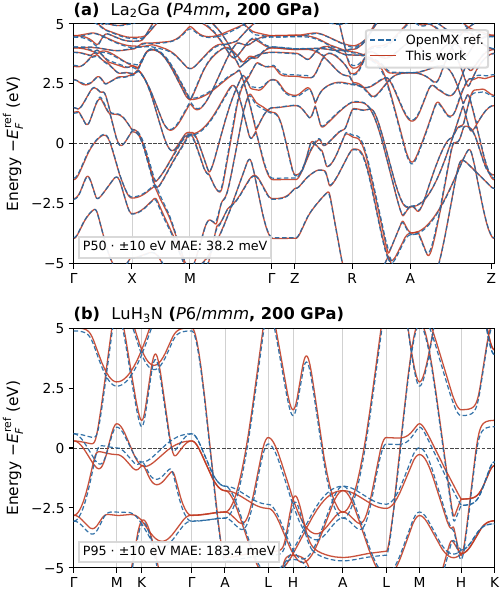}
\par\nointerlineskip
\setlength{\abovecaptionskip}{3pt}
\caption{Fixed-density bands of (a) $\mathrm{La}_2\mathrm{Ga}$ ($P4mm$) and (b) $\mathrm{LuH}_3\mathrm{N}$ ($P6/mmm$) at 200 GPa, along continuous paths within $E_F^{\rm ref}\pm5$ eV. Red solid: model density; blue dashed: reference density; both use the reference Fermi energy as the energy zero. Annotated MAEs (38.2 and 183.4 meV) refer to the full-test evaluation protocol (original paths, $\pm10$ eV window), placing the two structures at the 49.3rd and 94.5th empirical percentiles of the model band error.}
\label{fig:bands}
\end{figure}

\subsection{Band calculations from predicted densities}

Within \(E_F^{\rm ref}\pm10\) eV, the mean per-structure band error is 69.7 meV (95\% CI 54.2--92.1 meV) for the predicted density, compared with 645.5 meV for the atomic reference. The median and P95 are 38.9 and 193.9 meV for the model and 511.1 and 1545.7 meV for the atomic reference. Mean errors are 70.4 meV for HPCSD and 67.4 meV for Materials Project. Source-resolved summaries are given in Supplemental Material Table S7. The model improves on the atomic reference in 9,180 structures and has higher error in 163.

Figure 4 illustrates two high-pressure rare-earth compounds at 200 GPa. \(\mathrm{La}_2\mathrm{Ga}\) (\(P4mm\)), whose band error is near the median, closely matches the DFT reference near the Fermi energy. Even \(\mathrm{LuH}_3\mathrm{N}\) (\(P6/mmm\)), which lies in the upper error tail, captures the main band dispersion. Their MAEs over the displayed \(E_F^{\rm ref}\pm5\) eV window are 33.7 and 188.3 meV, respectively. Together with the full-test statistics, these examples indicate that the predicted charge densities support reliable band calculations across most high-pressure structures.

\section{Discussion and conclusions}

Benchmarks on compressed \(\mathrm{H_3S}\) show that the released ambient-pressure models Uni-HamGNN, DeepH-UMM, and EdenGNN all incur substantial band errors. In pressure-stratified testing, the released EdenGNN model loses its advantage over an atomic reference in the 200--300 GPa interval and becomes less accurate than that reference at 300 GPa and above. Incorporating high-pressure training data enables a single charge-density model with shared parameters to reduce the mean density error from 7.59\% to 1.05\% (median from 7.22\% to 0.72\%) and the mean band error from 645.5 to 69.7 meV (median from 511.1 to 38.9 meV) across 9,343 held-out structures up to 1000 GPa. In every HPCSD pressure interval, the median band error remains at or below 54 meV, less than one-eighth of the atomic-reference value. These results demonstrate consistent accuracy across the pressure range studied.

Of the 51 structures for which the density error exceeds that of the atomic reference and the 163 for which the band error does so, only 25 are in both groups. Thus, an improvement in the real-space density error relative to the atomic reference does not necessarily translate into an improvement in the band error; downstream band accuracy should therefore be evaluated directly. Evaluation of the present model is limited to structures within the training-pressure range, and its errors are measured relative to non-spin-polarized, scalar-relativistic PBE calculations in OpenMX.

Learning the electronic redistribution beyond an atomic reference substantially reduces both density and band errors, supporting a single universal charge-density model for electronic-structure prediction across high-pressure chemical systems. Future work could extend this approach to pressure extrapolation, spin-polarized states, and spin--orbit coupling.

\section*{Acknowledgments}

We acknowledge financial support from the National Key R\&D Program of China (Grant No.~2022YFA1402901), the National Natural Science Foundation of China (NSFC, Grant No.~12188101), the Shanghai Science and Technology Program (No.~23JC1400900), the Guangdong Major Project of Basic and Applied Basic Research (Future Functional Materials under Extreme Conditions, Grant No.~2021B0301030005), the Shanghai Pilot Program for Basic Research---Fudan University 21TQ1400100 (Grant No.~23TQ017), the robotic AI-Scientist platform of the Chinese Academy of Sciences, and the New Cornerstone Science Foundation. We also thank the Shanghai Innovation Institute for providing the computational resources used in this work.
\bibliography{references-v9}
\end{document}